%% file: main.tex
\documentclass[11pt]{article}
\usepackage[preprint]{acl}
\usepackage{times}
\usepackage{latexsym}
\usepackage[T1]{fontenc}
\usepackage[utf8]{inputenc}
\usepackage{microtype}
\usepackage{amsmath,amssymb,booktabs,graphicx}
\newcommand{\direct}{\textsc{Direct FP8}}
\newcommand{\production}{\textsc{C8V16}}

\newcommand{\sffs}{SFFS}
\definecolor{methodbg}{HTML}{E4F4EF}
\definecolor{sffsblue}{HTML}{1855A0}
\newcommand{\ours}[1]{\begingroup\setlength{\fboxsep}{0pt}%
  \colorbox{methodbg}{\makebox[3.65em][r]{\strut #1\hspace{.35em}}}\endgroup}
\newcommand{\best}[1]{\textbf{#1}}
\newcounter{algorithm}
\title{SFFS: Sparse FlashAttention with FP8 Softmax}
\input{authors}

\begin{document}
\maketitle

\begin{abstract}
Faster matrix multiplication has exposed softmax
exponentiation as a bottleneck in long-context attention.
From NVIDIA H100 to B200, peak BF16 matrix throughput
doubled per streaming multiprocessor per cycle, while
exponential throughput stayed constant. Blackwell Ultra
and Rubin address this imbalance by increasing exponential
throughput. We ask a complementary question: which scores
need an exponential at all?
We introduce SFFS, Sparse FlashAttention with FP8 Softmax.
SFFS sets an entry of the unnormalized softmax matrix \(P\)
to zero when its score falls below a cutoff relative to
the running row maximum. It evaluates the remaining
exponentials with FP8 inputs and outputs. The same test
identifies entire blocks that can be skipped in the
product of \(P\) and the value matrix \(V\) (\(PV\)).
In numerical emulation across three Qwen models and three
multiple-choice benchmarks, mean accuracy falls by
0.72 percentage points relative to an FP16 softmax reference.
At 32K tokens, Qwen3-4B recovers 98.7\% of target words
on RULER's Common Words Extraction task, compared with
99.3\% for the reference. In a separate prefill analysis
at this length, SFFS can skip 92.6\% of score exponentials
and 40.2\% of eligible \(PV\) blocks.
\end{abstract}

\section{Introduction}
Dense self-attention applies softmax to the score
of every unmasked query--key pair \citep{transformer}.
FlashAttention avoids storing the full score matrix by
processing tiles \citep{flashattention,flashattention2}.
Yet even with low-precision matrix products, the number
of exponentials still grows quadratically with prompt length.

The shift is clearest when we compare what one
streaming multiprocessor (SM) can do in one cycle.
From H100 to B200, BF16 matrix throughput doubled
from 4,096 to 8,192 FLOPs. Exponential throughput
stayed at 16 operations and shared memory reads
at 128 bytes \citep{flashattention4}. For a
\(128\times128\) tile with head dimension 128, the
FlashAttention-4 throughput model assigns 1,024 cycles
to exponentiating the scores on B200, as many as
both BF16 matrix products combined. FP8 and FP4
matrix products further increase the relative cost of
softmax \citep{flashattention3,sageattention3,hifa4}.

One way to relieve this bottleneck is to evaluate
more exponentials per cycle. Blackwell Ultra doubled
the FP32 and FP16/BF16 rates over Blackwell. Rubin
doubled the FP16/BF16 rate again while keeping the
FP32 rate unchanged \citep{blackwellultra,rubin}
(Table~\ref{tab:vendor-exp}). In software,
FlashAttention-4 shifts some exponentials to
general-purpose arithmetic units \citep{flashattention4}.
We ask a complementary question: \emph{Which scores
need an exponential, and how precisely must we
evaluate it?}

Consider a score ten units below the running row maximum.
Its exponential, \(e^{-10}\), rounds to zero in unscaled
FP8 E4M3. Scaling makes it representable, but computing
every such term can be costly. Discarding all small terms
indiscriminately risks removing substantial probability
mass over a long context. And even when most terms can
be dropped, a single retained entry can keep a whole
matrix block active.

We propose \textbf{SFFS} (Sparse FlashAttention with FP8
Softmax). Let \(Q,K,V\) denote queries, keys and values,
and \(P\) the unnormalized exponentials of the shifted
scores. Between \(QK^\top\) and \(PV\), SFFS tests each
shifted score once. The result determines both whether
to evaluate the exponential and, together with adjacent
scores, whether to issue a block product. We make three
contributions:

\begin{itemize}
\item \textbf{FP8 exponentiation for online softmax.}
We quantize both the input and output of the
exponential. Its known output range lets us use
a fixed scale without estimating a maximum for
each tile.
\item \textbf{Selective exponentiation.}
We derive a cutoff from the unscaled E4M3 range and apply
it before rounding the difference. We quantify the trade-off
between the number of omitted terms, their probability mass
and long-context retrieval.
\item \textbf{Joint exponential and block selection.}
We show when the score comparisons identify exactly the
nonzero entries of the FP8 operand. This lets block-sparse
\(PV\) reuse the softmax decision without further pruning,
while preserving elementwise savings inside active blocks.
\end{itemize}

\section{Related Work}
\paragraph{Low-bit attention.}
FlashAttention-3 overlaps softmax with matrix products;
SageAttention and HiFA4 reduce the cost of those products
with low-bit operands
\citep{flashattention3,sageattention2,sageattention3,hifa4}.
Quantizing \(P\) for the second product does not itself
lower the precision of the exponential that produces \(P\).
VFA and Fused-Softmax reorganize computation between vector
and matrix units \citep{vfa,fusedsoftmax}. SFFS changes the
number and precision of score exponentials instead.

\paragraph{Approximating softmax.}
BAPS studies E4M3 inputs and outputs for base-2
exponentiation and adopts HiF8 with block-aware rescaling
\citep{baps}. EFQ-Softmax maps scores directly to
block-scaled E2M1 codes \citep{efq}. VC-Attention
and Rowmax-H15 also approximate the conversion from
scores to low-bit operands \citep{vcattention,rowmax}.
We use fixed scaling \citep{pcast} and the same quantized
\(P\) in the denominator and numerator \citep{hifa4,efq}.
Our question is which inputs need to reach that conversion
at all, and what their locations imply for \(PV\).

\paragraph{Sparse attention.}
BigBird prescribes a sparse pattern \citep{bigbird};
XAttention and SpargeAttention estimate block importance
from the input \citep{xattention,spargeattention}.
The closest comparison is BLASST, which uses online
softmax statistics to bypass softmax and value products
for entire blocks \citep{blasst}. Rubin supports structured
2:4 compression before softmax \citep{rubin}. SFFS neither
constrains each group to a fixed density nor requires an
entire block to be negligible before omitting an exponential.
It still computes dense \(QK^\top\). We isolate these
decisions on identical scores rather than compare kernel
speeds across implementations.

\section{Method}
\begin{figure*}[!t]
\centering
\includegraphics[width=\textwidth]{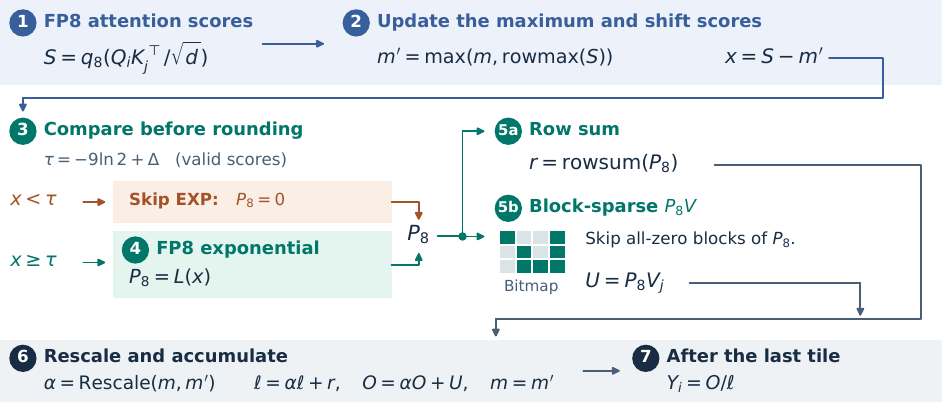}
\caption{SFFS processes one query tile against successive key--value tiles (steps 1--6).
The score test selects which entries require exponentiation.
The row sum and the block-sparse product
use the same \(P_8\). Step 7 normalizes once, after the last tile.}
\label{fig:fp8-pipeline}
\end{figure*}

Figure~\ref{fig:fp8-pipeline} shows one query tile.
Throughout, \emph{FP8 softmax} refers to FP8 scores and
exponential inputs and outputs, not to the precision of
every reduction. We write \(q_8\) for conversion to
E4M3FN with saturation and rounding to nearest, ties
to even. Masked positions are excluded; \(-\infty\)
denotes a mask, not an FP8 code.

\subsection{Online softmax}
For query tile \(Q_i\) and key tile \(K_j\), let \(S_j\)
denote their scaled, causally masked scores. Online softmax
maintains a row maximum \(m_j\), a normalizer \(\ell_j\) and
a matrix \(O_j\) of unnormalized outputs
\citep{onlinesoftmax,flashattention2}. Starting with
\(m_0=-\infty,\ \ell_0=0,\ O_0=0\), the exact update is
\begin{align}
m_j &=\max(m_{j-1},\operatorname{rowmax}(S_j)),\\
x_j &= S_j-m_j,\quad P_j=\exp(x_j),\\
\alpha_j &=\exp(m_{j-1}-m_j),\\
\ell_j &= \alpha_j\ell_{j-1}+\operatorname{rowsum}(P_j),\\
O_j &= \alpha_j O_{j-1}+P_j V_j.
\end{align}
Row-wise operations broadcast over columns. After the last tile,
\(Y_i=O_j/\ell_j\). In SFFS, valid scores are
\(q_8(Q_i K_j^\top/\sqrt d)\) with FP8 operands. Each finite
maximum is itself an FP8 score.

\subsection{Which scores need an exponential?}
For each valid entry, \(x\leq 0\) implies \(0<e^x\leq1\).
The smallest positive E4M3FN subnormal is \(2^{-9}\)
\citep{fp8formats}. Taking logarithms gives a natural starting
point for \emph{unscaled} exponentials:
\begin{equation}
2^{-9}\le e^x\le1
\iff -9\ln 2\le x\le0 .
\label{eq:range}
\end{equation}
We set the cutoff on the score difference to
\begin{equation}
\tau=-9\ln 2+\Delta .
\label{eq:cut}
\end{equation}
We use \(\Delta=0\) by default and lower it to retain more
scores. The order of operations matters: \(-6.125\)
and \(-6.25\) round to the same E4M3FN value, \(-6\),
but only the former exceeds \(-9\ln 2\). We therefore
test the difference \emph{before} rounding it to FP8.

For a score difference \(x\), SFFS uses
\begin{equation}
P_8(x)=
\begin{cases}
L(x) & x\ge\tau,\\
0 & x<\tau .
\end{cases}
\label{eq:p}
\end{equation}
Here \(L\) is the scaled FP8 exponential:
\[
 L(x)=q_8\!\left(448\exp(q_8(x))\right)/448 .
\]
Since the exponential is at most one, multiplying
by 448 maps its range to the positive E4M3FN
range without overflow. Dividing after rounding
restores the scale for both the row sum and \(PV\).
The factors do not cancel across rounding:
the smallest positive decoded value falls from
\(2^{-9}\) to \(2^{-9}/448\). Equation~\ref{eq:range}
therefore motivates our default cutoff, not the
underflow boundary of \(L\).

\input{sffs_algorithm}

\paragraph{Row rescaling.}
The factor \(\alpha\) is computed once per row per tile.
Unlike the score comparison, this path first rounds
\(t=q_8(m_{j-1}-m_j)\). The function \(\operatorname{Rescale}\)
returns zero for an unset previous maximum or \(t<-9\ln2\);
otherwise it returns \(q_8(e^t)\). The offset changes only the
score test in Eq.~\ref{eq:p}.

\subsection{From selective EXP to block-sparse \texorpdfstring{\(PV\)}{PV}}
A row sum uses individual entries, whereas a matrix engine
issues products in blocks. We can determine both from the
score test. For every tested cutoff
\(-10\leq\tau\leq-9\ln 2\), monotone rounding gives
\(q_8(x)\geq-10\) whenever \(x\geq\tau\). Thus even the
smallest retained scaled exponential is at least
\(448e^{-10}\approx0.0203>2^{-9}\) before output rounding.
For any block \(b\) of 16 queries by 32 keys,
\begin{equation}
 B_b=\bigvee_{k\in b}[x_k\ge\tau]
     =\bigvee_{k\in b}[P_{8,k}\ne0],
 \label{eq:support}
\end{equation}
where brackets denote predicates and \(\bigvee\) denotes
logical OR. The first form allows bitmap construction in
parallel with exponentiation. Our reference uses the second.
For finite \(V\), skipping a block with \(B_b=0\) leaves
the exact product for this \(P_8\) unchanged. No second
threshold or sparsity target is needed.

Algorithm~\ref{alg:sffs} gives the logical update. The emulator
also rounds the tile sum \(r\) and tile product \(U\) to FP8
before accumulation (Appendix~\ref{app:software}).
The row sum uses every retained entry, including those
in partially filled blocks.

\begin{figure*}[!t]
\centering
\includegraphics[width=\textwidth]{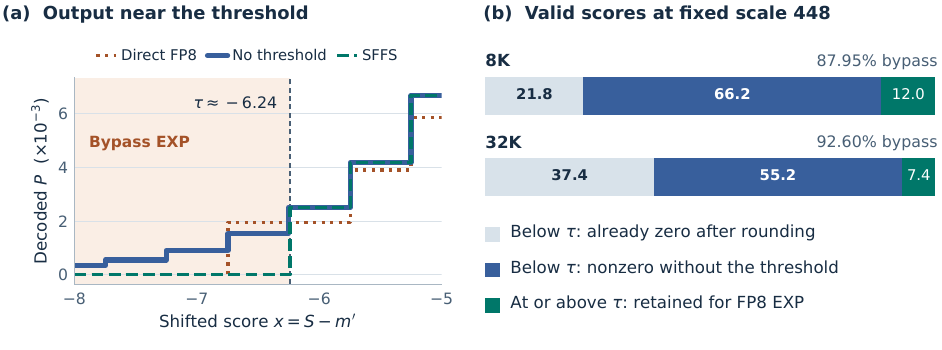}
\caption{Which small entries of \(P\) does SFFS remove?
(a) A numerical sweep near the default cutoff. Scaling before rounding preserves
values that unit-scale FP8 loses. (b) We apply both encodings to identical
4B prefill scores. The two
left segments together give the fraction of valid scores that bypass EXP.
Only the middle segment changes a nonzero scaled code to zero.}
\label{fig:threshold}
\end{figure*}

\section{Numerical Analysis}
\label{sec:analysis}
\paragraph{What hard clipping adds.}
Clipping each shifted score from below at \(\tau\)
avoids tiny exponentials but changes a row's normalizer.
For the set \(T\) of valid scores below \(\tau\) in a tile,
the excess before rounding is
\[
 |T|e^\tau-\sum_{k\in T}e^{x_k}\ge 0 .
\]
At the default cutoff, 128 very small terms in one
tile can thus add nearly \(128/512=0.25\) relative
to a maximum term of one. SFFS adds no such mass,
but it discards the original contributions.

\paragraph{How much mass is removed?}
We measure the loss on the scores observed during
prefill. Each tile \(j\) has valid positions \(I_j\)
and a set \(T_j\) below the cutoff when processed.
The running maximum \(m_j\) can change, so we
express all contributions relative to the final
row maximum \(m_*\). The omitted fraction is
\begin{equation}
\delta=\frac{\sum_j e^{m_j-m_*}\sum_{k\in T_j}e^{x_{j,k}}}
             {\sum_j e^{m_j-m_*}\sum_{k\in I_j}e^{x_{j,k}}}.
\label{eq:tail-mass}
\end{equation}
We recompute these reference exponentials without
rounding them to FP8. Rebasing changes their scale,
not which positions were dropped.

\paragraph{An exact-arithmetic bound for dropping alone.}
For one normalized attention row \(a\), suppose the removed set has
mass \(\delta=\sum_{i\in T}a_i<1\), and let \(a'\) be the vector after
dropping \(T\) and renormalizing. The total increase on retained
entries equals the removed mass, giving \(\|a-a'\|_1=2\delta\).
Let \(\mu_T\) and \(\mu_R\) be the conditional value means on
the removed and retained sets. If \(\delta>0\), the output
change after dropping is \(\delta(\mu_R-\mu_T)\).
For values with \(\|v_i\|\le M\), it therefore satisfies
\[
\left\|\sum_i(a_i-a_i')v_i\right\|\le 2M\delta .
\]
This bound is for the same scores and values under exact
renormalization; it does not cover exponential rounding, finite
state, approximate \(\alpha\), or complete-model accuracy.
Because \(\delta\) is row-specific, its mean does not bound the worst query.

\paragraph{Which omissions require elementwise selection?}
A block can contain many small scores even if it
cannot be skipped. Consider fully valid blocks of
\(b\) entries. Let \(Z\) be the number of omitted
exponentials in those blocks and \(B_0\) the number
of entirely zero blocks. By Eq.~\ref{eq:support},
each such block contains exactly \(b\) omissions.
For \(Z>0\), the fraction of omissions \emph{inside
blocks still needed for \(PV\)} is
\begin{equation}
 1-\frac{b B_0}{Z}.
 \label{eq:inside}
\end{equation}
A strategy that skips exponentials only in these
empty blocks cannot exploit this fraction without
changing the block shape or dropping more entries.

\section{Experimental Setup}
\paragraph{Tasks and models.}
We evaluate three Qwen models on MMLU, ARC-Challenge
and HellaSwag \citep{mmlu,arc,hellaswag}, weighting each
model--task pair equally. Long-context evaluation uses
RULER Common Words Extraction (CWE) \citep{ruler}.
We measure the fraction of ten target words recovered
under greedy decoding within 120 tokens. Each length
has 100 prompts. We evaluate 4B and 27B through 128K
and stop at the native 32K context of Qwen3-8B without
YaRN \citep{qwen8card}. On hybrid 27B, only the 16
full-attention layers change. Appendix~\ref{app:setup}
details the calibration split and diagnostic subsets.

\paragraph{References and controls.}
We compare with PyTorch scaled dot-product attention
(SDPA) on FP16 tensors and a mixed-precision reference
we call \production{}. The latter uses tile-scaled FP8
operands in both matrix products but computes exponentials
and their row sums in FP16 before encoding \(P\) for
\(PV\). This reference keeps the matrix operands at eight
bits while retaining FP16 softmax. It is not a matched
ablation of EXP alone.

\direct{} uses unit scale for \(P\) and rounds the
EXP input and output, the unscaled score product,
online sums and final output to FP8. To isolate
individual changes, we also vary EXP input precision,
the cutoff and block skipping one at a time at fixed
output scale. Model runs emulate FP8 exponentiation
with quantization and dequantization. The emulator
evaluates the full tile and masks rejected entries;
we count the evaluations that SFFS can omit.

\paragraph{Measurement.}
We count valid prefill scores below the cutoff, excluding
masked scores, decoding and row rescaling. We count
all-zero \(16\times32\) blocks among complete blocks
with at least 507 of 512 valid entries. Each skipped
block avoids \(512d_v\) multiply-accumulates for value
width \(d_v\), but other blocks may still load the same
values. We report operation counts, not elapsed-time
savings. Paired 95\% intervals use the 2.5th and 97.5th
percentiles of 2,000 bootstrap resamples of prompts,
keeping all targets and methods together.

\begin{table*}[!t]
\centering
\setlength{\tabcolsep}{3pt}
\begin{tabular*}{\textwidth}{@{\extracolsep{\fill}}llrrrrr@{}}
\toprule
 & & \multicolumn{3}{c}{Accuracy (\%)} &
\multicolumn{2}{c}{SFFS minus reference (pp)}\\
\cmidrule(lr){3-5}\cmidrule(l){6-7}
Model & Benchmark & SDPA & C8V16 & \ours{SFFS} & SDPA & C8V16\\
\midrule
4B & MMLU & 66.75 & 66.67 & \ours{64.83} & -1.92 & -1.84\\
 & ARC-Challenge & 86.52 & 85.84 & \ours{85.32} & -1.19 & -0.51\\
 & HellaSwag & 70.35 & 70.18 & \ours{69.14} & -1.21 & -1.04\\
\midrule
8B & MMLU & 71.86 & 71.82 & \ours{71.20} & -0.66 & -0.62\\
 & ARC-Challenge & 91.13 & 91.55 & \ours{90.36} & -0.77 & -1.19\\
 & HellaSwag & 84.31 & 84.18 & \ours{82.93} & -1.37 & -1.24\\
\midrule
27B & MMLU & 82.32 & 82.27 & \ours{82.20} & -0.12 & -0.06\\
 & ARC-Challenge & 97.18 & 97.27 & \ours{97.18} & 0.00 & -0.09\\
 & HellaSwag & 82.46 & 82.25 & \ours{82.35} & -0.11 & +0.10\\
\midrule
\multicolumn{2}{l}{Macro-average} & 81.43 & 81.34 & \ours{80.61} & -0.82 & -0.72\\
\bottomrule
\end{tabular*}
\caption{Multiple-choice accuracy. C8V16 uses FP8 matrix operands and FP16 softmax.
The shaded column identifies SFFS. We average the nine rows equally and compute differences
in percentage points (pp) before rounding. The dense \(PV\) control gives the same nine accuracies.}
\label{tab:e2e}
\end{table*}

\section{Results}
\subsection{What changes in model quality?}
Across the nine model--task pairs, SFFS averages
80.61\% accuracy, compared with 81.34\% for
\production{} and 81.43\% for SDPA
(Table~\ref{tab:e2e}). The mean gap of 0.72 pp
from \production{} hides variation across models.
It reaches 1.84 pp on 4B MMLU but stays below
0.13 pp on all three 27B tasks.

The same variation appears in language modeling.
On 4B, SFFS changes perplexity from 11.23 to 11.18
on WikiText-103 windows and from 17.10 to 17.36
on PG-19 windows relative to \production{}.
These modest differences do not predict performance
on a task that requires retrieving specific words
from a long prompt. We examine that case next.
Appendix~\ref{app:extra-quality} gives the sampling
protocol and additional document evaluations.

\begin{figure*}[!t]
\centering
\includegraphics[width=\textwidth]{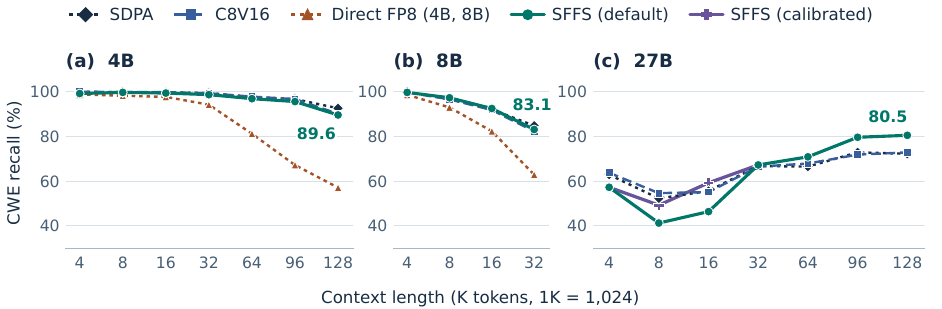}
\caption{Target-word recall on RULER CWE. The 8B model uses its native context without extension.
On 27B, all curves use the same prompts held out from cutoff selection. The purple line differs from the
default only at 8K and 16K. Table~\ref{tab:cwe-8b-27b} reports full-set results, including Direct FP8 on 27B.}
\label{fig:cwe-by-model}
\end{figure*}

\subsection{Long-context retrieval}
\paragraph{Full attention.}
On 4B, the gap between SFFS and Direct FP8 grows
from 0.4 pp at 4K to 32.5 pp at 128K
(Figure~\ref{fig:cwe-by-model}). At 128K, SFFS recovers
896 of 1,000 targets, five fewer than \production{}
and 30 fewer than SDPA. On 8B at 32K it recovers
831, compared with 823 and 848, respectively.
Direct FP8 recovers 571 and 629 targets in these two
settings. These contrasts concern the complete attention
path; the controlled comparisons below isolate individual
rounding and selection decisions.

\paragraph{Hybrid attention.}
The default cutoff does not transfer uniformly to 27B.
At 8K and 16K it trails SDPA by 11.00 and 9.25 pp
on the evaluation subset. We select a lower cutoff for
each length on separate calibration prompts after
observing the drop. Recall on
the held-out prompts improves by 8.00 and 12.88 pp
relative to the default (Table~\ref{tab:offset}), leaving
a gap of \(-3.00\) and \(+3.63\) pp to SDPA.
The price of retaining more entries is that fewer than
0.03\% of eligible blocks can now be skipped.

At 64K, 96K and 128K, SFFS with the default cutoff
recovers more targets than SDPA. At 128K the paired
comparison is 644 versus 578 out of 800. This measures
which words appear within the output budget, not the
numerical fidelity of the attention outputs.

\begin{table}[!htbp]
\centering
\setlength{\tabcolsep}{1pt}
\begin{tabular*}{\columnwidth}{@{\extracolsep{\fill}}lrr@{}}
\toprule
27B CWE & 8K & 16K\\
\midrule
SDPA & 52.25 & 55.63\\
C8V16 & 54.63 & 55.13\\
SFFS, default & 41.25 & 46.38\\
SFFS, calibrated & \ours{49.25} & \ours{59.25}\\
\midrule
Gain (pp) & \(+8.00\) & \(+12.88\)\\
95\% CI (pp) & \([0.50,15.25]\) & \([5.50,21.13]\)\\
\bottomrule
\end{tabular*}
\caption{27B recall (\%) after cutoff selection.
Gains and paired 95\% intervals compare calibrated
and default SFFS on the same held-out prompts.
The cutoffs are \(-9.238\) and \(-10.000\).}
\label{tab:offset}
\end{table}

\subsection{How much computation can be omitted?}
\begin{figure*}[!t]
\centering
\includegraphics[width=\textwidth]{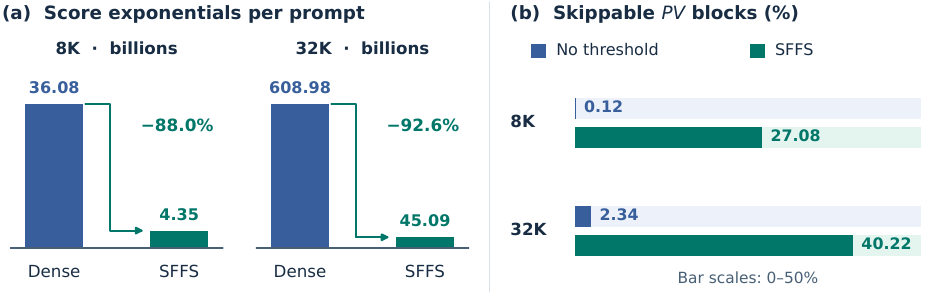}
\caption{Effect of the cutoff on identical 4B prefill scores. (a) The bars count valid scores and retained
scores per prompt, with a separate scale for each length. (b) Percentage of eligible blocks that are
entirely zero under FP8 rounding alone and with the default cutoff, both at scale 448.}
\label{fig:work}
\end{figure*}

\paragraph{Selective exponentiation.}
On 4B at 32K, a prompt has 608.98 billion valid
scores on average. Only 45.09 billion pass the
cutoff, reducing the required exponentials by 92.60\%
(95\% interval: 92.58--92.61\%). At 8K the counts
fall from 36.08 to 4.35 billion (Figure~\ref{fig:work}a).

\paragraph{What does the cutoff add to FP8 rounding?}
We encode identical scores twice with scale 448.
At 32K, 37.4\% of valid scores already yield zero
after rounding. A further 55.2\% would have nonzero
codes but fall below the cutoff (Figure~\ref{fig:threshold}b).
Both groups bypass EXP. Only the second changes \(P_8\).
Together they make 40.22\% of eligible blocks skippable,
up from 2.34\% with rounding alone. The paired difference
is 37.87 pp (95\% interval: 37.81--37.94). At 8K the
fraction rises from 0.12\% to 27.08\%
(Figure~\ref{fig:work}b).

\begin{figure*}[!t]
\centering
\includegraphics[width=\textwidth]{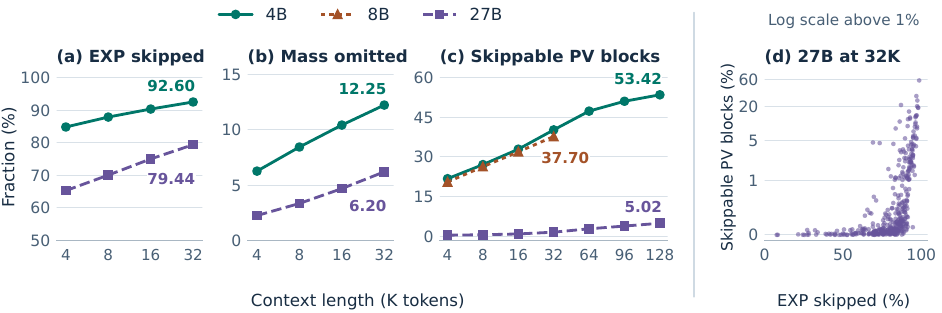}
\caption{From individual scores to matrix blocks. (a,b) Fraction of valid scores below the cutoff
and their mean share of each row's reference mass, measured through 32K. (c) Skippable \(PV\)
blocks at the default cutoff over all evaluated lengths. (d) Each point is a query head on 27B
at 32K; the vertical axis is logarithmic above 1\%.}
\label{fig:mass}
\end{figure*}

\paragraph{Why do the savings diverge?}
At 32K, 4B and 27B omit 92.60\% and 79.44\% of
score exponentials. The omitted entries carry on
average 12.25\% and 6.20\% of each row's reference
mass (Eq.~\ref{eq:tail-mass}). Yet on the full
prefill sets, the fractions of skippable blocks
are 40.20\% and 1.67\%. Even at 128K the gap
persists: 53.42\% versus 5.02\%
(Figure~\ref{fig:mass}a--c).

To locate the difference, we inspect all 384 query
heads in the 27B full-attention layers at 32K.
Of the 95 heads that omit at least 90\% of exponentials,
68 can skip fewer than 5\% of blocks
(Figure~\ref{fig:mass}d). Across heads, \textbf{97.9\%
of omitted exponentials in fully valid blocks lie
inside blocks that still need multiplication}
(Eq.~\ref{eq:inside}). Holding \(P_8\) fixed and grouping
32 keys with one query rather than 16 raises the empty
fraction from 1.66\% to 28.73\% in this audit.
Even on 4B, at least 55.8\% of all omissions occur in
active blocks (Appendix~\ref{app:other-results}).

\subsection{Separating approximation from execution}
\begin{table}[!htbp]
\centering
\setlength{\tabcolsep}{1pt}
\begin{tabular*}{\columnwidth}{@{\extracolsep{\fill}}lrrr@{}}
\toprule
4B control & 8K I & 32K I & 32K II\\
\midrule
FP16 input & 100.0 & 99.5 & 99.0\\
FP8, no cutoff & 99.5 & 99.0 & 99.5\\
FP8, clipping & 0.0 & 0.0 & ---\\
SFFS, dense \(PV\) & 99.0 & 97.0 & 99.0\\
SFFS, sparse \(PV\) & \ours{99.0} & \ours{97.0} & \ours{98.5}\\
\bottomrule
\end{tabular*}
\caption{4B CWE recall (\%) at scale 448. Each column
compares the same 20 prompts (I: IDs 0--19; II: 20--39).
Only the last row skips blocks. Clipping was not repeated
on set II.}
\label{tab:matched-modes}
\end{table}

\paragraph{EXP precision and cutoff.}
Table~\ref{tab:matched-modes} fixes the scores' precision,
output scale, rescaling rule and tile sizes. At 32K,
rounding only the EXP input from FP16 to FP8 changes
recall by \(-0.5\) pp on set I and \(+0.5\) pp on set II.
Clipping small differences to \(-9\ln2\) gives zero
recall on set I, consistent with the excess mass in
Section~\ref{sec:analysis}. Omitting those terms instead
gives 97.0\% with dense \(PV\). Relative to no cutoff,
the paired changes are \(-2.0\) and \(-0.5\) pp
(95\% intervals \([-4.0,-0.5]\) and \([-1.5,0.0]\)).

\paragraph{Dense versus sparse multiplication.}
With fixed inputs on one 4K prompt per model, the two
implementations returned identical tensors in all
1,692 calls audited on 4B and 496 on 27B.
This local check does not guarantee identical generation.
Across seven lengths on 4B, enabling sparse \(PV\) changes
recall by at most 0.2 pp (Figure~\ref{fig:4b-fg-paired}).
On 8B at 32K, 96 prompts tie and four lose a total of
seven targets, reducing recall from 83.8\% to 83.1\%.

\section{Discussion}
NVIDIA PTX 9.5 and AMD CDNA4 document base-2
exponentials for 16- and 32-bit operands
\citep{nvidia-ptx-ex2,amd-cdna4}. Huawei's Ascend
PTO interface specifies FP16 or FP32 for the natural
exponential \texttt{TEXP} \citep{ascend-texp}.
None of these interfaces specifies an exponential
with E4M3 inputs and outputs. We therefore evaluate
the numerical effect of FP8 exponentiation by emulation.

The cutoff determines which scores contribute to attention.
The block shape determines whether the resulting sparsity
can reduce matrix computation. Lowering the cutoff on 27B
improves retrieval at 8K and 16K but leaves almost every
block active. These offsets were selected for this model
and these lengths; they need not transfer.
A kernel could then use selective exponentiation with a
dense matrix product. The same decision need not be
optimal on 4B, where more than half of the eligible
blocks are empty at 128K.

The cutoff also changes what a matrix engine can
exploit. Within a block that remains active, zeros in
\(P\) could reduce switching energy on hardware that
gates multiplications by zero \citep{scnn}. Skipping
a whole block can save arithmetic, but requires a
schedule that avoids issuing the product. Our H100
reference writes intermediate block products and is
slower than standard dense multiplication
(Appendix~\ref{app:software}). A fused kernel must
offset the cost of selection and indexing. Neither the
operation counts nor the isolated timings establish an
end-to-end speedup or a reduction in device power.

\section{Conclusion}
SFFS uses one score comparison to decide which
softmax exponentials to evaluate in FP8 and which
blocks of \(PV\) to multiply. Mean accuracy across nine
model--task pairs falls by 0.72 percentage points
relative to an FP16 softmax reference. At 32K on
Qwen3-4B, only 7.4\% of valid scores require
exponentiation and 40.2\% of eligible \(PV\) blocks
can be skipped.

The hybrid 27B model shows why the order of these
decisions matters. At 32K, 79.4\% of exponentials
can be omitted but only 1.7\% of blocks can be
skipped. By selecting scores first and grouping them
only for \(PV\), SFFS reduces demand on exponential
units even when nearly every matrix block is needed.

\bibliography{references}

\clearpage
\appendix
\section{Models, Tasks, and Reproducibility Settings}
\label{app:setup}
\paragraph{Models and attention coverage.}
We run Qwen3-4B-Thinking-2507 and Qwen3.8-27B on H100,
and Qwen3-8B on RTX PRO 5000 \citep{qwen4card,qwen8card,qwen27card}.
On 27B, the 16 full-attention layers have 24 query heads each
(layers 3, 7, \(\ldots\), 63, numbered from zero). The remaining
layers are unchanged and excluded from all counts.
The 8B model supports 32K natively. Its configuration
allows 40,960 positions, below the next test length
of 65,536. We do not extend positional embeddings.

\paragraph{Tasks and scoring.}
We use MMLU test (14,042), HellaSwag validation (10,042)
and ARC-Challenge test (1,172) \citep{mmlu,arc,hellaswag}.
ARC includes 4 three-choice, 1,165 four-choice and 3
five-choice questions. We preserve option order and score
the next-token logits of the answer letters. On 8B, the
MMLU and HellaSwag comparisons use aggregate results from
separate jobs, not paired confidence intervals.

Our CWE generator uses RULER's validation split with
seed 20260806, ten common words, and frequency parameters
30 for common words and 3 for other words. We size lists
with the model tokenizer. We append the answer prefix and decode
greedily for up to 120 tokens. We count each of the ten
targets once if it appears as a case-insensitive substring.
Only mentions within the token budget count. Nominal
lengths use \(1\mathrm{K}=1{,}024\) tokens.

\paragraph{Direct FP8 control.}
The three accuracies for \direct{} in
Table~\ref{tab:e2e}'s task order (MMLU, ARC-Challenge,
HellaSwag) are 63.05, 82.42 and 67.70 on 4B; 69.84, 89.76
and 82.12 on 8B; and 81.98, 96.84 and 82.24 on 27B
(percent; macro-average 79.55).

\paragraph{Supplementary tasks.}
Appendix~\ref{app:extra-quality} reports 4B token likelihood
on WikiText-103 and PG-19, science questions on GPQA Diamond,
frequent-word retrieval on RULER, document QA on LongBench
v1 and v2, and book-length questions on InfiniteBench.

\paragraph{Prompts and tile sizes.}
The default runs use 100 prompts per model and length.
For the 4B ablation we use IDs 0--19 at 8K and 32K,
then 20--39 at 32K. All completions reach the cap.
The matched prefill comparison encodes the same scores
two ways on IDs 0--19 along the dense \(PV\) trajectory.
Both use query/key tiles of 2,048/128. The 4B mass
diagnostic uses sparse \(PV\) and tiles of 1,024/128.

On 27B we choose offsets on IDs 0--19 at 8K and 16K.
Figure~\ref{fig:cwe-by-model}c uses IDs 20--99 throughout;
Table~\ref{tab:offset} compares the two cutoffs on this
subset. The default results in Table~\ref{tab:cwe-8b-27b}
include both subsets. Query/key tiles are 8,192/128.
Archived references match by ID, token count and target
list; without historical prompt hashes we cannot confirm
byte-for-byte identity.

Figure~\ref{fig:mass}a,b uses IDs 0--19 through 32K;
(c) uses all 100 prompts per length. We count blocks
in separate prefill runs on 4B and 8B and during
generation prefill on 27B. The head audit in (d)
uses IDs 0--4 at 32K. These subsets overlap, so
we do not add their sizes.

\paragraph{Structural eligibility.}
We partition prefill \(P\) into disjoint \(16\times32\)
blocks, excluding partial edges. We report the fraction
of all-zero blocks among those with at least 507 unmasked
entries with finite scores and running maxima.

\paragraph{Research tools.}
OpenAI Codex assisted with writing and revising the
manuscript, literature searches, experimental code,
data analysis and figures.

\section{Detailed 4B Results}

\begin{table*}[!t]
\centering
\begin{tabular}{lrrrrrr}
\toprule
Context & SDPA & C8V16 & \ours{SFFS} & Direct FP8 & Dense \(PV\) & SFFS minus dense (pp)\\
\midrule
4K & \best{100.0} & \best{100.0} & \ours{99.2} & 98.8 & 99.2 & 0.0\\
8K & \best{99.8} & \best{99.8} & \ours{99.7} & 98.2 & 99.7 & 0.0\\
16K & 99.7 & \best{99.8} & \ours{99.4} & 97.7 & 99.5 & -0.1\\
32K & \best{99.4} & 99.3 & \ours{98.7} & 94.2 & 98.8 & -0.1\\
64K & 97.6 & \best{97.8} & \ours{96.9} & 81.2 & 97.0 & -0.1\\
96K & \best{96.7} & \best{96.7} & \ours{95.6} & 67.2 & 95.8 & -0.2\\
128K & \best{92.6} & 90.1 & \ours{89.6} & 57.1 & 89.8 & -0.2\\
\bottomrule
\end{tabular}
\caption{4B CWE recall (\%, higher is better), 100 prompts per length.
Bold marks the best results including ties. The last column isolates
the observed change when enabling block skipping in SFFS.}
\label{tab:cwe}
\end{table*}

\begin{table}[!htbp]
\centering
\setlength{\tabcolsep}{2pt}
\begin{tabular*}{\columnwidth}{@{\extracolsep{\fill}}lrrr@{}}
\toprule
Context & C8V16 & \ours{SFFS} & Direct FP8\\
\midrule
4K & 0.001 & \ours{21.811} & 17.665\\
8K & 0.016 & \ours{27.117} & 23.236\\
16K & 0.094 & \ours{32.925} & 29.443\\
32K & 0.777 & \ours{40.199} & 37.397\\
64K & 2.831 & \ours{47.275} & 44.313\\
96K & 5.310 & \ours{50.985} & 47.901\\
128K & 7.238 & \ours{53.420} & 49.929\\
\bottomrule
\end{tabular*}
\caption{All-zero blocks in the quantized \(P\) operand (\% of
eligible blocks, 4B prefill, 100 prompts per length). The two
dense references also produce zeros. Only SFFS uses the block
pattern to skip \(PV\) computation.}
\label{tab:structure}
\end{table}

\begin{figure}[!htbp]
\centering
\includegraphics[width=\columnwidth]{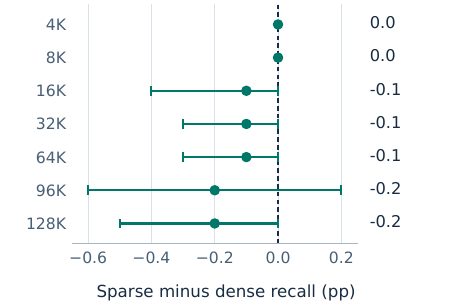}
\caption{Effect of enabling block skipping at fixed FP8 softmax.
Dots are mean paired recall differences on 100 4B CWE prompts per
length. Bars show 95\% percentile intervals over 2,000 prompt-pair
resamples. All observed recalls tie at 4K and 8K.}
\label{fig:4b-fg-paired}
\end{figure}

\paragraph{Different passes at 32K.}
The full 4B sample gives 40.199\% skippable blocks
(Table~\ref{tab:structure}). The matched subset gives
40.216\% (Figure~\ref{fig:work}b). In the separate mass
diagnostic, 95\% prompt bootstrap intervals are
92.58--92.61\% for scores below the cutoff,
12.21--12.29\% for their mean mass and
40.15--40.29\% for skippable blocks.

\paragraph{Why does direct quantization produce zeros?}
At \(x=-7\), \(e^x\) falls below \(2^{-10}\), halfway between
zero and the smallest positive E4M3FN code. \direct{} rounds
it to zero without an explicit comparison. At \(x=-6.5\),
\direct{} instead returns \(2^{-9}\), while \sffs{} still
returns zero. Figure~\ref{fig:threshold} contrasts this rounding
effect with a fixed-scale comparison on the same scores.

\section{Additional 4B Evaluations}
\label{app:extra-quality}

\begin{table*}[!t]
\centering
\setlength{\tabcolsep}{3pt}
\begin{tabular*}{\textwidth}{@{\extracolsep{\fill}}lrrrrrr@{}}
\toprule
Task and metric & \(n\) & SDPA & C8V16 & \ours{SFFS} & Direct FP8 & Dense \(PV\)\\
\midrule
WikiText-103: perplexity \(\downarrow\) & 32 & 11.196 & 11.227 & \ours{11.176} & 11.647 & 11.176\\
WikiText-103: token NLL \(\downarrow\) & 32 & 2.416 & 2.418 & \ours{2.414} & 2.455 & 2.414\\
PG-19: perplexity \(\downarrow\) & 32 & 17.003 & 17.096 & \ours{17.361} & 18.191 & 17.361\\
PG-19: token NLL \(\downarrow\) & 32 & 2.833 & 2.839 & \ours{2.854} & 2.901 & 2.854\\
\midrule
GPQA Diamond: accuracy (\%) \(\uparrow\) & 198 & 32.32 & 31.31 & \ours{33.33} & 27.78 & 33.33\\
GPQA Diamond: choice NLL \(\downarrow\) & 198 & 1.674 & 1.680 & \ours{1.714} & 1.738 & 1.714\\
\midrule
LongBench v2: accuracy (\%) \(\uparrow\) & 40 & 32.5 & 30.0 & \ours{37.5} & 45.0 & 37.5\\
LongBench v2: choice NLL \(\downarrow\) & 40 & 1.837 & 1.812 & \ours{1.969} & 1.861 & 1.969\\
InfiniteBench: accuracy (\%) \(\uparrow\) & 10 & 60.0 & 60.0 & \ours{60.0} & 60.0 & 60.0\\
InfiniteBench: choice NLL \(\downarrow\) & 10 & 1.661 & 1.234 & \ours{1.198} & 1.133 & 1.198\\
\midrule
RULER FWE: target recall (\%) \(\uparrow\) & 40 & 99.17 & 98.33 & \ours{95.83} & 90.83 & 95.83\\
\midrule
MuSiQue: F1 \(\uparrow\) & 40 & 4.99 & 5.09 & \ours{3.64} & 7.11 & 3.64\\
MultiFieldQA-en: F1 \(\uparrow\) & 40 & 26.89 & 27.22 & \ours{26.79} & 25.31 & 26.70\\
Qasper: F1 \(\uparrow\) & 40 & 11.45 & 12.81 & \ours{11.66} & 12.65 & 11.80\\
NarrativeQA: F1 \(\uparrow\) & 40 & 3.39 & 3.22 & \ours{3.29} & 3.27 & 3.23\\
\bottomrule
\end{tabular*}
\caption{Additional 4B evaluations. Shading identifies SFFS.
\(n\) counts text windows, questions or prompts. Dense \(PV\) disables
block skipping. The last four rows report token F1 on a 0--100 scale
for LongBench v1 QA subsets. Scores describe the evaluated samples;
we do not infer a ranking from the small subsets.}
\label{tab:extra-quality}
\end{table*}

Table~\ref{tab:extra-quality} separates likelihood, multiple choice
and open-ended generation. We do not pool their metrics. For the
document subsets and FWE, the evaluation script sorts examples by
the SHA-256 digest of \texttt{seed:ID} (seed 20260806) and takes
the first examples meeting the length constraints. GPQA uses
seed 42 to permute choices.

\paragraph{Language modeling.}
We compute perplexity by exponentiating the mean next-token
negative log-likelihood (NLL). WikiText-103 \citep{wikitext103}
uses 32 nonoverlapping windows of 2,048 tokens (65,504 predictions).
PG-19 \citep{pg19} uses one 4,096-token window per book from
32 test books (131,040 predictions). We fix the books and window
offsets across methods. Neither result is a full-corpus perplexity.

\paragraph{Multiple choice.}
We score the next-token logits for the four answer letters and
normalize over those choices for choice NLL. GPQA Diamond uses all
198 questions \citep{gpqa}. LongBench v2 uses 40 single-document
QA prompts with 8,192--32,768 input tokens \citep{longbenchv2}.
For InfiniteBench \citep{infinitebench}, we use ten English book
questions with 32,768--98,304 input tokens. All five methods answer
six correctly, but their choice NLLs differ. Neither this pilot
nor the LongBench v2 subset is a full benchmark evaluation.

\paragraph{Generation.}
For RULER Frequent Words Extraction (FWE) \citep{ruler},
we measure case-insensitive recall of three targets per prompt.
The 16,384-token budget includes up to 50 new tokens. Each
method reaches that limit on all 40 prompts.

For LongBench v1 \citep{longbench}, we report 40 prompts per QA task.
We compute normalized token F1 over the entire response and take the
highest score across reference answers. We use inputs of up to 32,768
tokens for MuSiQue \citep{musique} and 4,096--32,768 tokens for
MultiFieldQA-en, Qasper \citep{qasper} and NarrativeQA \citep{narrativeqa}.
The respective generation budgets are 32, 64, 128 and 128 tokens.
For every method and task, 39 or 40 responses reach the cap.
Consequently, full-response F1 reflects answer length and
truncation as well as retrieval.

\section{Additional Long-Context Results}
\label{app:other-results}
\begin{table*}[!t]
\centering
\setlength{\tabcolsep}{3pt}
\begin{tabular*}{\textwidth}{@{\extracolsep{\fill}}llrrrrr@{}}
\toprule
 & & \multicolumn{4}{c}{CWE recall (\%)} & Skippable \(PV\)\\
\cmidrule(lr){3-6}
Model & Context & SDPA & C8V16 & Direct FP8 & \ours{SFFS} & blocks, SFFS (\%)\\
\midrule
8B & 4K & 99.9 & 99.7 & 98.6 & \ours{99.7} & 20.563\\
 & 8K & 96.7 & 96.6 & 93.0 & \ours{97.3} & 26.336\\
 & 16K & 92.1 & 91.8 & 82.3 & \ours{92.5} & 31.922\\
 & 32K & 84.8 & 82.3 & 62.9 & \ours{83.1} & 37.702\\
\midrule
27B & 4K & 62.4 & 62.7 & 46.8 & \ours{58.9} & 0.535\\
 & 8K & 52.5 & 55.2 & 43.3 & \ours{38.7} & 0.696\\
 & 16K & 57.5 & 57.3 & 49.5 & \ours{46.7} & 0.994\\
 & 32K & 67.4 & 67.2 & 74.1 & \ours{67.8} & 1.669\\
 & 64K & 66.7 & 67.9 & 72.0 & \ours{70.1} & 2.935\\
 & 96K & 73.3 & 73.1 & 75.2 & \ours{79.2} & 3.972\\
 & 128K & 71.5 & 72.7 & 70.2 & \ours{80.2} & 5.015\\
\bottomrule
\end{tabular*}
\caption{Full-set CWE results with the default cutoff. All columns use 100 prompts per length.
Figure~\ref{fig:cwe-by-model}c restricts the 27B recall comparison to prompts held out from calibration.
The last column counts only eligible prefill blocks, as in Figure~\ref{fig:mass}c.}
\label{tab:cwe-8b-27b}
\end{table*}

\paragraph{8B at 16K.}
On IDs 0--19, the FP16 EXP-input control, FP8 without a cutoff,
SFFS with dense \(PV\) and SFFS with sparse \(PV\) recover
90.0\%, 90.5\%, 89.5\% and 89.5\% of targets, respectively.
At fixed FP8 precision and dense \(PV\), the paired effect
of the cutoff is \(-1.0\) pp (95\% interval: \([-6.0,3.5]\)).
Dense and sparse \(PV\) tie on every prompt. All responses
reach the 120-token cap. Table~\ref{tab:cwe-8b-27b} gives the
full 100-prompt comparison.

\paragraph{27B beyond 32K.}
At 128K, SFFS recovers 802 of 1,000 targets
versus 715 for SDPA and 727 for \production{}.
At 64K, 96K and 128K, respectively, 79, 72 and
63 SFFS responses reach the token limit. Small changes
in the logits can change the greedy continuation,
and CWE does not penalize extraneous words. Higher
recall need not mean a closer approximation to SDPA.

\paragraph{Run selection.}
Earlier 27B runs had fewer valid blocks than predicted
by the causal mask on 3 of 100 prompts at 96K and 48
at 128K. We replaced the entire length series with
a common configuration (Appendix~\ref{app:software}),
not just the affected prompts. None of the three final
long runs triggered these checks.

\paragraph{Omissions in active blocks.}
For 4B at 32K, even a conservative estimate places
most omissions inside active blocks. Let \(A\) be
the number of eligible nonempty blocks, \(K\) the
total number of retained scores and \(D\) the total
number dropped, including edges. The \(A\) blocks
contain at least \(507A\) valid entries and at most
\(K\) retained ones. Thus at least \((507A-K)/D\)
of all omissions occur in these blocks.
The matched 32K run gives \(A=14{,}200{,}488{,}396\),
\(K=901{,}789{,}233{,}185\) and
\(D=11{,}277{,}846{,}184{,}543\), hence a lower
bound of 55.8\%.

The 27B head audit contains \(1{,}975{,}716{,}480\)
fully valid blocks. Within them, the cutoff removes
\(803{,}835{,}420{,}380\) entries, of which
\(32{,}710{,}851\times512\) lie in empty blocks.
Equation~\ref{eq:inside} therefore gives 97.92\%.
Partitioning the same blocks into groups of 1, 4,
8 or 16 query rows at width 32 gives empty fractions
of 28.73\%, 8.42\%, 3.66\% and 1.66\%. This
changes the unit of execution, not the scores.

\section{Choosing the Score Threshold}
\label{app:diagnostics}
\begin{figure*}[!t]
\centering
\includegraphics[width=\textwidth]{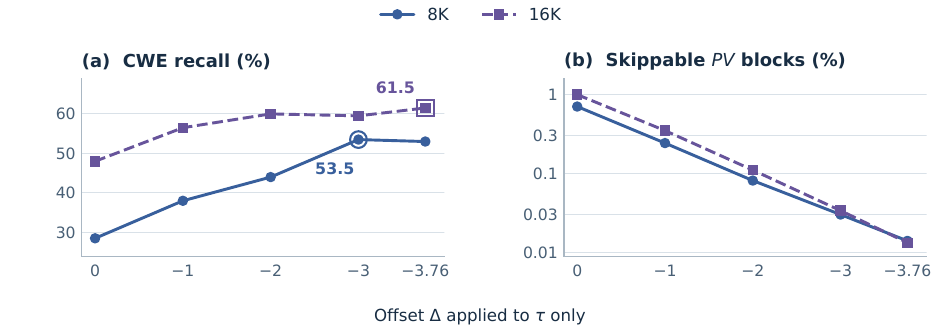}
\caption{Lowering the score cutoff on the 27B calibration set. Left:
outlined markers identify the best observed recall at each length.
Right: skippable blocks as a percentage of eligible blocks (log scale).
The scale for \(P\) and the row rescaling rule are fixed.}
\label{fig:offset-sweep}
\end{figure*}

\begin{table}[!htbp]
\centering
\setlength{\tabcolsep}{1pt}
\begin{tabular*}{\columnwidth}{@{\extracolsep{\fill}}rrrrr@{}}
\toprule
 & \multicolumn{2}{c}{Recall (\%)} & \multicolumn{2}{c}{Blocks (\%)}\\
\cmidrule(lr){2-3}\cmidrule(l){4-5}
\(\tau\) & 8K & 16K & 8K & 16K\\
\midrule
\(-6.238\) & 28.5 & 48.0 & 0.7033 & 0.9957\\
\(-7.238\) & 38.0 & 56.5 & 0.2425 & 0.3488\\
\(-8.238\) & 44.0 & 60.0 & 0.0813 & 0.1103\\
\(-9.238\) & \best{53.5} & 59.5 & 0.0302 & 0.0338\\
\(-10.000\) & 53.0 & \best{61.5} & 0.0140 & 0.0133\\
\bottomrule
\end{tabular*}
\caption{27B recall and skippable blocks, 20 prompts per
length. Bold marks the highest recall in each column.
Offsets are \(0,-1,-2,-3\) and \(-10+9\ln2\).}
\label{tab:offset-all}
\end{table}

\begin{table*}[!t]
\centering
\setlength{\tabcolsep}{2pt}
\begin{tabular*}{\textwidth}{@{\extracolsep{\fill}}lll@{}}
\toprule
Step & Algorithm & Numerical reference\\
\midrule
1. Scores & FP8 \(Q,K,V,S\) & Round \(QK^\top\) to FP16; scale, then encode \(S\)\\
2. Maximum & FP8 \(m,m'\) & Select a finite score from this or a prior tile\\
3. Threshold & Test \(S-m'\) & Compare before rounding the difference to FP8\\
4. EXP & FP8 exponential \(L(x)\) & Fixed scale 448 for \(P\); unit scale for \(\alpha\)\\
5a. Row sum & \(r=\operatorname{rowsum}(P_8)\) & Sum in FP16, then round the tile sum to FP8\\
5b. Product & \(U=P_8V_j\) & FP32 block products and sum, then FP16 and FP8\\
6. Rescaling & FP8 \(\alpha\) & Round the maximum difference before EXP\\
6--7. Output & Online updates and division & Running sums as specified below; FP16 output\\
\bottomrule
\end{tabular*}
\caption{Algorithm~\ref{alg:sffs} and its software implementation.
FP8 denotes the represented values, not a hardware instruction.
The initial maximum and masked entries are handled separately.}
\label{tab:precision}
\end{table*}

\paragraph{What changes at 8K?}
With dense \(PV\) on the same 20 prompts, removing the
cutoff raises recall from 28.5\% to 48.0\% at fixed FP8
precision. Using an FP16 input to EXP without the cutoff
gives 46.0\%. With the default cutoff, using a higher-precision,
unthresholded \(\alpha\) gives 32.5\%, and enabling block
skipping alone leaves recall at 28.5\%. The largest effect
here comes from which scores reach EXP.

\paragraph{Why can a negative offset help?}
At fixed scores, decreasing \(\tau\) restores the entries
in \([\tau,-9\ln2)\). For example, the default
cutoff discards \(x=-8\). With \(\Delta=-3\), \(L(-8)\)
returns a positive code because \(448e^{-8}\approx0.150\).
The removed mass in Eq.~\ref{eq:tail-mass} cannot increase
for the same score tensors. This tightens the bound for
dropping alone, but does not imply monotone recall: changes
in one layer alter later scores and generated tokens.
At 8K the last two settings differ by only one recovered
target out of 200 (Table~\ref{tab:offset-all}).

\paragraph{Choosing an offset.}
We maximize recall on IDs 0--19 separately at 8K and 16K
(Table~\ref{tab:offset-all}), then fix \(\Delta=-3\) and
\(\Delta=-10+9\ln 2\), respectively. On IDs 20--99,
the paired 95\% intervals for the recall difference from SDPA
are \([-8.5,2.5]\) and \([-2.5,10.1]\) pp. The fraction of
skippable blocks falls from 0.694\% to 0.029\% at 8K and
from 0.994\% to 0.015\% at 16K. With calibration, 75 and
72 of 80 responses reach the token limit, respectively.

\section{Precision and Timing Measurements}
\label{app:software}

\begin{table}[!htbp]
\centering
\setlength{\tabcolsep}{1pt}
\begin{tabular*}{\columnwidth}{@{\extracolsep{\fill}}lrrr@{}}
\toprule
& Tensor & \multicolumn{2}{c}{EXP per SM per cycle}\\
\cmidrule(l){3-4}
GPU & PFLOP/s & FP32 & FP16/BF16\\
\midrule
Hopper H100 & 0.99 & \(1\times\) & ---\\
Blackwell B200 & 2.25 & \(1\times\) & \(1\times\)\\
Ultra B300 & 2.25 & \(2\times\) & \(2\times\)\\
Rubin & 4.00 & \(2\times\) & \(4\times\)\\
\bottomrule
\end{tabular*}
\caption{Dense FP16/BF16 Tensor Core peak per GPU
from H100 SXM \citep{h100spec} and HGX specifications
\citep{hgxspec}. EXP rates are per SM per cycle
relative to B200 \citep{flashattention4,rubin}.
H100 and B200 each issue 16 scalar exponentials
per SM per cycle. No separate H100 half-precision
rate is reported.}
\label{tab:vendor-exp}
\end{table}

\paragraph{Numerical emulation.}
FP16 tensors carry E4M3FN values (Table~\ref{tab:precision}).
We test \(S-m'\) before FP8 rounding. The emulator
computes \texttt{torch.exp} in FP16 on rounded inputs,
scales by 448, rounds to FP8, masks rejected positions
and decodes in FP16. Reported EXP omissions are
algorithmic counts, not measured instructions.

\paragraph{Optional implementation check.}
Separately from model evaluation, we tabulate the
mapping from FP8 input codes to FP8 output codes
(256 one-byte entries). The CPU test indexes
only retained entries. At the default cutoff, its
decoded \(P\) matches the emulator on all 31,745
finite nonpositive FP16 bit patterns, including
both signed zeros. This check tests the mapping,
not the throughput of a fused kernel.

The sparse path pads edges, gathers active
blocks and scatters products into a zeroed
buffer. Online sums and division use FP16 except for
27B SFFS retrieval and its calibration runs, which
use FP32. Tile quantization stays fixed. We return
zero for a zero denominator and otherwise clamp
it from below at the smallest normal state value.

\begin{table}[!htbp]
\centering
\setlength{\tabcolsep}{1.7pt}
\begin{tabular*}{\columnwidth}{@{\extracolsep{\fill}}llr@{}}
\toprule
Op. & Implementation & Median (\(\mu\mathrm{s}\))\\
\midrule
EXP & Decode, EXP, encode & 26.80\\
    & Byte lookup & 12.13\\
\midrule
\(PV\) & \texttt{torch.matmul} & 13.09\\
    & Bitmap only & 14.72\\
    & Bitmap and indices & 49.88\\
    & Matched dense & 178.58\\
    & Matched sparse & 170.69\\
\bottomrule
\end{tabular*}
\caption{H100 timings. EXP uses 1,048,576 input codes.
\(PV\) uses 512 queries, 128 keys, eight heads of width 128
and 49.80\% block sparsity.}
\label{tab:software-microbench}
\end{table}

\paragraph{Reference timings.}
Table~\ref{tab:software-microbench} reports median
CUDA-event times (nine rounds of 50 calls after warm-up).
EXP excludes selection; both paths agree on all codes.
Matched \(PV\) outputs agree on eight synthetic inputs.
Sparse \(PV\) takes 4.4\% less time than matched dense
\(PV\). Both are slower than
\texttt{torch.matmul}.

\end{document}

%% file: authors.tex
\author{Hui Dong, Haowei Wen, Yanzhao Li, Zhiyuan Zhang, Mingen Zheng, Hui Wang \\
Huawei Technologies Co., Ltd., Shanghai, China \\
\texttt{donghui24@huawei.com}}

%% file: sffs_algorithm.tex
% Logical tile operations; Table tab:precision specifies emulation rounding.
\begin{figure*}[!t]
\centering
\begin{minipage}{\textwidth}
\refstepcounter{algorithm}\label{alg:sffs}%
\hrule\smallskip
\textbf{Algorithm \thealgorithm\quad SFFS: selective FP8 exponentiation and block-sparse \(PV\)}\par
\smallskip\hrule\smallskip
\renewcommand{\arraystretch}{1.10}
\begin{tabular}{@{}r@{\quad}l@{}}
1: & \textbf{Input:} FP8 tiles \(Q_i,\{K_j,V_j\}\), head dimension \(d\), offset \(\Delta\) (default \(0\)).\\
2: & \(\tau=-9\ln 2+\Delta,\qquad m=-\infty,\quad \ell=0,\quad O=0\)\\
3: & \textbf{for each} visible key--value tile \(j\) \textbf{do}\\
4: & \quad \(S=\operatorname{CausalMask}\big(q_8(Q_iK_j^\top/\sqrt d)\big)\)\\
5: & \quad \(m'=\max(m,\operatorname{rowmax}(S)),\qquad x=S-m'\)\\
6: & \quad \textcolor{sffsblue}{\(P_8=L(x)\) where \(x\ge\tau\), and \(P_8=0\) elsewhere.}\\
7: & \quad \textcolor{sffsblue}{\(B=\operatorname{BlockAny}_{16\times32}(P_8\ne0)\)}\quad (Eq.~\ref{eq:support})\\
8: & \quad \(r=\operatorname{rowsum}(P_8)\)\\
9: & \quad \textcolor{sffsblue}{\(U=\operatorname{SpMM}(P_8,V_j;B)\)}\\
10: & \quad \(\alpha=\operatorname{Rescale}(m,m')\)\\
11: & \quad \(\ell=\alpha\ell+r,\qquad O=\alpha O+U,\qquad m=m'\)\\
12: & \textbf{end for}\\
13: & \textbf{return} \(Y_i=O/\ell\)
\end{tabular}
\smallskip\hrule
\end{minipage}
\end{figure*}